\documentclass[11pt,reqno]{amsart} 
\usepackage{amsmath, amssymb, amsthm, mathtools, amsfonts}
\usepackage{cancel} 
\usepackage{url}
\usepackage{color}
\usepackage{fullpage} 
\newtheorem{theo}{Theorem}[section]
\newtheorem{prop}[theo]{Proposition}
\newtheorem{lemma}[theo]{Lemma}

\newtheorem{defi}[theo]{Definition}
\newtheorem{rem}[theo]{Remark}
\newtheorem{exa}[theo]{Example}

\newtheorem{assumption}[theo]{Assumption}

\def\Rb{{\mathbf R}}

\def\Xb{{\mathbf X}}
\def\Yb{{\mathbf Y}}

\def\Er{{\mathbb E}}

\def\Nr{{\mathbb N}}

\def\Pr{{\mathbb P}}
\def\Qr{{\mathbb Q}}
\def\Rr{{\mathbb R}}

\def\Ac{{\mathcal{A}}}

\def\Cc{{\mathcal{C}}}

\def\Ec{{\mathcal{E}}}
\def\Fc{{\mathcal{F}}}

\def\Ic{{\mathcal{I}}}

\def\Kc{{\mathcal{K}}}

\def\Pc{{\mathcal{P}}}

\def\Sc{{\mathcal{S}}}

\def\ba{{\rm \bf ba}}
\def\one{{\rm \bf 1}}
\def\({\left(}     
\def\){\right)}    
\def\[{\left[}     
\def\]{\right]}

\def\as{{\frenchspacing a.s.}~}
\numberwithin{equation}{section}

\begin{document}
\title{Principles of Cooperative Pricing in Insurance}
\author{Philippe Artzner, Delia Coculescu$^1$, Freddy Delbaen$^2$}
\thanks{It is with deep sadness that during the preparation of this manuscript we learned the passing of our co-author Philippe. We dedicate this work to his memory. We will always remember his well formulated questions and remarks.}
 \thanks{$^1$Department of Mathematical Modelling and Machine Learning, University of Zurich. Email: delia.coculescu@math.uzh.ch}
\thanks{$^2$Departement f\"ur Mathematik, ETH Z\"urich, R\"{a}mistrasse
   101, 8092 Z\"{u}rich, Switzerland. Email: delbaen@math.ethz.ch}
\date{\today}


\begin{abstract}

When an insurer may default, actuarial pricing is no longer a conventional cost-allocation problem from the collective risk to its components: premia and equity finance the insurer's asset base, the asset level determines contractual recoveries, and these defaultable recoveries in turn determine what policyholders should pay. We develop a utility-free cooperative framework that resolves this circularity, in which fuzzy Arrow--Debreu coalitional games serve as an effective insurance pricing tool. Our resulting cooperative game is non-standard and generally non-convex, so classical core-existence results for convex games do not apply.

For convex, commonotonic default-free valuation functionals satisfying suitable continuity conditions, we prove that the induced non-convex insurance game nevertheless has a non-empty core and construct an economically explicit class of equilibrium premium rules. In equilibrium, each contract is priced as the expected value of its defaultable payoff under a pricing measure belonging to the subgradient of the aggregate liability, while the insurer's equity contribution is determined endogenously as the value of its limited-liability payoff. The framework therefore jointly determines contract-level premia and equity capital, allocates insolvency risk across policyholders, and allows the insurer to retain its surplus without requiring utility assumptions or ex post surplus participation by the insured.

\end{abstract}
\maketitle

\section{Introduction}

Insurance pricing is once again confronting a question that is both classical and up to date: how should a group of policyholders contribute to a common pool when the insurer itself may be exposed to insolvency? In recent years, the risk environment has become more hostile to traditional diversification arguments. Climate-related catastrophes, large secondary perils, pandemics and other accumulation risks have produced losses of a scale that strains the balance sheet of private insurers and widens protection gaps.  
Swiss Re \cite{SwissRE} estimates that global insured losses from natural catastrophes reached USD 137 billion in 2024, while total economic losses reached USD 318 billion, leaving USD 181 billion uninsured; it also reports a persistent real growth trend of 5-7\% per year in insured catastrophe losses. 
At the same time, supervisors have intensified their focus on climate-related risk and solvency resilience (\cite{IPCC}). 
This context makes it increasingly important to develop quantitative tools that do more than assess default risk at the collective level: they should also explain how insolvency risk enters the valuation of individual contracts and how it should be allocated across policyholders in a stable and economically meaningful way. 

This allocation problem is specific to insurance. In frictionless financial markets, prices are tied to no-arbitrage relations among tradable assets. In insurance, by contrast, the principle of insurable interest prevents agents from taking arbitrary long and short positions in losses they do not bear. Policyholders enter the market with pre-existing exposures and must decide whether to participate in a pool, not how to replicate payoffs by trading. For that reason, cooperative game theory provides the more natural equilibrium language. Coalitions of agents seeking to be insured can compare the cost of remaining within the grand coalition to the cost of breaking away, and fair prices are those that suitably allocate the diversification benefits of the pool to its units. This perspective becomes essential once one recognises the circularity at the heart of defaultable insurance contracts: the premia collected and the insurer's capital position are connected, the capital position determines default risk and hence contract payoffs, and those payoffs in turn determine what insured agents are willing to pay ex ante in terms of premia. This circularity is the equilibrium problem we address in this paper.   

Our starting point is Coculescu and Delbaen \cite{CocDel20a}, which formulated fairness of insurance contracts in the presence of insurer default risk within a cooperative-game framework. That paper distinguished between time-0 cost allocation and time-1 allocation of defaultable payoffs, and showed that when aggregate liabilities are priced by a convex commonotonic premium functional, and time-0 allocation (premia) is determined using core allocation for convex games, fairness generally requires policyholders to participate in the insurer's surplus. The economic reason is that convexity captures diversification at the collective level, but does not fully internalise contract-specific losses in default; fair surplus sharing then appears as a time-1 correction for this mismatch. The paper closed by explicitly raising two additional questions: first, if cooperative game theory, and in particular the concept of core allocations, can still be used to design premium functionals such that defaultable contracts no longer require surplus to be redistributed to insureds; and second, how fair time-0 allocations should then be defined. The present paper is intended as a direct answer to those questions.

The contribution of the present paper is to show that this next step can indeed be taken. Instead of starting from a convex premium aggregator in presence of insolvency risk, and then compensating default exposure through ex post surplus participation, we only require convexity for the default-free valuation functional, denoted  $\Pc$. This convex  default-free functional only serves for valuation in cases where the insurance firm is over-capitalised, and solvent in any scenario. In the general case, capital levels may be insufficient to cover full liability in some states of the world. In this case premium aggregators should depend on the level of capital. We propose that insurance plans are described by a liability vector $(X_1,...,X_n)$, a target capital level $K$, and a premium allocation, to be found in equilibrium.  The actual defaultable payoffs $(Y_1,...,Y_n)$, are generated by the plan under bankruptcy priority rules, without benefit participation. Fairness is defined by comparing, for every coalition, the cost of its residual risk after entering the plan to the cost of covering its aggregate risk directly. This leads to a cooperative game with characteristic function
$$
c(S)=\mathcal P\!\left(\sum_{i\in S}X_i\right)-\mathcal P\!\left(\sum_{i\in S}(X_i-Y_i)\right),
$$
which is not a convex game in general. Nevertheless, the paper shows that the core of this game is non-empty and equilibrium premia are precisely the core allocations. In particular, allocations induced by suitable pricing measures in the subgradient/core of the valuation functional generate equilibrium premia, while the insurer's equity capital is identified endogenously. In this way, the paper provides a cooperative pricing principle for defaultable insurance contracts in which the insurer may keep the surplus, while default risk is still priced and allocated contract by contract, using expected values under a pricing measure. 

This places the paper in a first stream of literature that starts from actuarial premium principles and portfolio-level valuation. B\"uhlmann's \cite{Buhl87} top-down approach and the convex premium principles of Deprez and Gerber \cite{DG} established the idea that insurance premia should reflect the insurer's aggregate liability and strategic balance-sheet considerations rather than merely the expected loss of isolated contracts. The later development of distortion pricing, Choquet integration and commonotonic valuation --- through Yaari \cite{Yaa}, Schmeidler  \cite{Schm}, and the actuarial literature following Denneberg \cite{Denn1}  --- provided a rich class of nonlinear premium principles that remain especially relevant for catastrophe-type risks. The coherent risk-measure framework of Artzner, Delbaen, Eber and Heath \cite{ADEH1}, \cite{ADEH2} gave these ideas a robust dual representation and made it possible to work systematically with scenario sets and subgradients. The present paper stays within that general valuation tradition, but changes the object of allocation: what is allocated is not only aggregate premium or capital, but the economic cost of defaultable payoffs at the level of individual contracts.

A second, closely related stream is the literature on capital allocation and cooperative pricing. Delbaen \cite{Pisa}  formulated coherent capital allocation in explicitly coalitional terms. Tsanakas and Barnett \cite{TsanakasBarnett} connected risk capital allocation with cooperative pricing of insurance liabilities, while  Buch and Dorfleitner \cite{BuchDorfleitner}, and Dhaene, Tsanakas, Valdez and Vanduffel \cite{DhTsVaVa}  developed allocation principles under convex or coherent risk measures. More recent work by Boonen, Tsanakas and W\"uthrich \cite{BoonenTsanakasWutrich}, by Boonen, De Waegenaere and Norde \cite{BoonenDeWNorde}, and by Boonen and Koster \cite{BoonenKoster}, has extended these ideas to non-linear aggregation, generalized Aumann-Shapley-type rules, and axiomatic risk sharing under constraints. This literature answers how diversification benefits and capital costs should be shared. At the same time, its main object is typically the allocation of a firm-level capital requirement or aggregate portfolio value. Our problem is more insurance-specific and introduces insolvency: contract payoffs themselves are state-dependent and defaultable, so a fair allocation requires a joint treatment of valuation, capital support and bankruptcy-limited recoveries.

A third stream studies insurance demand and contract design under insurer nonperformance, limited liability or solvency constraints. Beginning with Doherty and Schlesinger \cite{DohertySchlesinger}, and continuing with Cummins and Mahul \cite{CumMah} and Mahul and Wright \cite{MahWri}, this literature shows how default risk changes optimal coverage and insurance demand. More recent work considers equilibrium recoveries under limited liability, pooling and solvency regulation from the policyholder perspective, catastrophe insurance under solvency regulation, optimal insurance design under limited liability, and endogenous default in insurance and reinsurance contracts. These contributions are close to ours in motivation, since they all emphasize that default rules, capital levels and recoveries materially affect the value of insurance. The present paper differs, however, in both method and equilibrium concept. Rather than solving a representative-policyholder expected-utility problem or a partial-equilibrium contract-design problem, we solve a cooperative pricing problem: fair premia are those for which no coalition prefers to leave the pool once defaultable payoffs are taken into account. This distinction is important when the aim is not only to measure insurer default risk, but to allocate that risk across contracts in a way that is ex ante stable. 

 Summarising, this paper builds a bridge between actuarial premium principles, cooperative cost allocation and the economics of defaultable insurance. Its starting point is the insight from Coculescu and Delbaen \cite{CocDel20a} that without  surplus participation of the insured agents, insurer insolvency may bring in some non-convexity of the total premium functional. We show that, with an appropriate  cooperative equilibrium notion tailored to insurance plans, one can derive premia and equity capital, and that, despite the resulting non-convexity of the cooperative game,  solutions exist in the commonotonic case. Thus, we propose a  principled way to allocate insolvency risk across contracts, so that pricing, capital and fairness remain aligned at the level of the individual claims, where insurance is actually written.

The remainder of the paper is organised as follows. Section \ref{sec:model} introduces the economic framework, as well as the notation and definitions used in the paper. Section \ref{sec:results} presents the main results. Proving these results necessitates additional theoretical development, which is carried out in the two subsequent sections: Section \ref{sec:Proofs} establishes the required results on submodular set functions and Choquet integration --- the technical apparatus behind the valuation functional used throughout the paper, deliberately deferred until after the statement of the main results --- and Section \ref{sec:equilibria} develops our concept of actuarial pricing based on fuzzy Arrow--Debreu coalitional games and completes the proofs of the main results. Section \ref{conclusion} discusses extensions to solvency regulation and re-insurance, and concludes.

\section{Fair premium allocation with insolvency: definitions}\label{sec:model}
  We consider a one period model with time set $\{0,1\}$. At time $0$, there are $n$ agents (the potential policyholders) seeking to insure their individual risk exposure. In addition to the agents $1,\ldots, n$, there is also an insurer, who will bear the index 0.

  Uncertainty in the insurance market at time 1 is represented by the probability space $(\Omega,\Fc,\Pr)$,  and the individual risks are represented by the non-negative, non-degenerate (i.e. not constant) random variables $(X_i)$ for $i = 1,\cdots, n$, with  $X_i$ being the risk of agent $i$. In this paper, we assume that there is no financial market, except the num\'eraire, and that, for simplicity, the num\'eraire is kept constant, equal to 1. To insure for their risks,  agents have the option to buy an insurance contract from the insurer who might be subject to insolvency risk. We also suppose that there is an alternative insurance option (either by a competitor, or a reinsurance company)  that can provide default-free contracts, because of a very large capital, exceeding the level of all possible claims.  Under this assumption, we propose some fair pricing rules for the defaultable contracts. 
  
To define ``fairness'', we adopt a cooperative game setting. Agents are analysing the cost allocations that correspond to participation in different coalitions, i.e.,  subsets of the set $N:=\{1,...,n\}$, when buying defaultable contracts, plus default-free re-insurance, versus default-free contracts. The cooperative game is described in subsection \ref{sec:fairnesssetting}, where we give the definition of the fair insurance contracts and make the connection with the core of a (non-convex) game.    

The following remain fixed through our analysis and they characterise the grand coalition $N$:
\begin{itemize}
\item[-] the risks of the agents, or liability vector: 
$$
\Xb=(X_i)_{i\in N},
$$
where $X_i\in L^\infty_+(\Omega,\Fc,\Pr)$, for all $i$.
\item[-] and (hence) the total liability, or collective risk: 
$$
L:=\sum_{i\in N}X_i.
$$
 \end{itemize}
 
 Given the liability vector $\Xb$,  the insurer decides on a level of initial asset value $K$ and proposes an insurance contract with premium $\pi_i$ to each agent $i$. The difference  $\pi_0:= K-\sum_{i=1}^n\pi_i$ represents the insurer's own funds (or shareholder contribution, or equity capital value at time 0).  In practice, the capital has to fulfil some regulatory constraints, see our discussion in Section \ref{conclusion}. For now, we assume it is exogenous and we focus on the capital allocation problem. In equilibrium, the contracts are ``fair'' and all the agents are assumed to accept the proposed insurance plan, as they do not have better outside options, and the targeted asset value $K$ will be equal to  the sum of the premia collected from all the insurance contracts plus the shareholder contribution $\pi_0$.
  Below is a formal definition of the elements of an insurance plan:
\begin{defi}
\begin{itemize}
\item[(a)] For a fixed asset value $K\geq 0$, a {\em premium allocation} is a vector $\boldsymbol \pi:=(\pi_i)_{i\in N}\in\Rb_+^{n}$  satisfying  $\sum_{i\in N} \pi_i\leq K$, where $\pi_i$ is the premium paid by the insured agent $i$ with $i\in N$. 
\item[(b)] For a fixed asset value $K$, the insured agent $i\in N$ receives at time 1 an actual indemnity (potentially affected by the default risk on the insurance company):
	\begin{equation}\label{payoff}
Y^{(\Xb,K)}_i: =X_i\one_{\{K\geq L\}}+\frac{X_i}{L}K\one_{\{K<L\}}=\frac{X_i}{L}\(K\wedge L\).
\end{equation}
The vector of random variables $\Yb^{(\Xb,K)}:=(Y^{(\Xb,K)}_1,...,Y^{(\Xb,K)}_n)$ satisfying \eqref{payoff} is called the insured's {\em payoff vector}.
\item[(c)] An {\em insurance plan} is a triple $(\Xb, K, \boldsymbol \pi )$  with corresponding premium allocation $\boldsymbol \pi$. The insurance plan is said to be {\em defaultable} if $\Pr(\sum_{i\in N} X_i > K)>0$. 
\item[(d)] Given an insurance plan $(\Xb, K, \boldsymbol \pi )$, the {\em shareholder contribution} is given by  
$$\pi_0:=K-\sum_{i\in N}\pi_i. $$
\end{itemize}
\end{defi}

In financial terms, insolvency can be simply defined as the situation when liabilities exceed assets. It is an event observable at time 1, at the end of the insurance period.   With shareholder contribution $\pi_0$, if all $n$ agents accept at time 0 the insurance plan $(\Xb, K,\pi)$, then the insurance firm reaches the targeted asset value $K$. Insolvency is described by the  $\Fc$-measurable event $\{K < L\}$. Indeed, under our assumption of constant num\'eraire, initial asset value equals asset value at time 1. By the limited liability of the
shareholders, the outcome for the shareholders is 
\begin{equation}\label{payoff0}
Y^{(\Xb,K)}_0:=(K-L)^+.
\end{equation}
For insured agents, the actual indemnities received at time $1$ in insolvency satisfy equal priority for all insured agents, cf. \eqref{payoff}.

We see that the expression of the shareholder payoff in \eqref{payoff0} corresponds to a put-option payoff with underlying risk $L$ and strike $K$. This is in line with  the classical Merton view on modelling equity in presence of default risk (\cite{Merton74}), with some important modifications. Merton's model assumes a firm with liability consisting of zero-coupon bonds with face value $L$ (a constant) and with risky assets $K$, and then uses the arbitrage pricing theory to derive the price of equity and liability, both assumed to be traded on a financial market.  For an insurance firm, the liability consisting in the collective risk $L$ is random, at the opposite of the corporate bonds having a constant face value. Importantly, as insurance liability is typically not traded on a financial market, making the use of arbitrage theory would be inadequate.  Also, note that we consider the insurance firm's assets constant and equal to $K$ (the total capital at time 0 is invested in a safe asset and we abstract from discounting); generalisations where the asset value at time 1 is random will be considered in future research. 

Therefore, instead of arbitrage arguments that apply in the financial setting, we shall  employ a  game theoretical approach to ``evaluate'' this   option  and determine a time 0 cost $\pi_0$, representing shareholder contribution, for obtaining the random payoff $Y^{(\Xb,K)}_0$, representing the dividend payment to shareholders at time 1. 
Similarly, our approach attributes  a time 0 cost $\pi_i$, representing the premium to be paid by an insured agent $i$, in order to receive the random payoff $Y^{(\Xb,K)}_i$ in \eqref{payoff}, representing the actual indemnity for contractual risk  $X_i$.

\begin{rem}As the payoffs \eqref{payoff} of the insurance contracts depend on the asset level $K$, and $\sum_{i\in N} Y^{(\Xb,K)}_i=L\wedge K$, we expect that the total premium $\sum_{i\in N}\pi_i$ to be a functional of $L\wedge K$. Indeed, this property will be apparent later (cf. Theorem \ref{prop:Main1}).
\end{rem}

To sum up, with a fixed capital $K$, our problem is a cost allocation problem in presence of insolvency, that may be summarised in two steps:
\begin{itemize}
\item[(i)] finding the total premium, that is $\sum_{i\in N} \pi_i$ (equivalently, this consists in splitting $K$ in total premium $\sum_{i\in N} \pi_i$ and equity capital $K-\sum_{i\in N} \pi_i$);
\item[(ii)] determining premium allocation per contract. 
\end{itemize}In practice, the premium should also cover expenses. This  is not considered in this paper, since decisions on this part are usually not made on actuarial grounds.

\subsection{Default-free premium aggregator functional}\label{sec:defaultfree}
We first introduce the case of an insurance company that has no risk of insolvency, as the overall asset value $K$ is very large, exceeding  the collective risk $L\geq 0$ almost surely.  We assume that for the solvent insurer,  the risk $L$  is evaluated independently of the asset value of the insurance company, using a functional $\Pc$ that is exogenously specified, as described next.

 \begin{defi}\label{defP} A mapping $\Pc\colon L^\infty\rightarrow \Rr$ is called a {\em  convex valuation function} if the following properties hold
 \begin{enumerate}
 \item if $0\le \xi\in L^\infty$ then $\Pc(\xi)\ge 0$.
 \item $\Pc$ is convex i.e. for all $\xi,\eta\in L^\infty$, $0\le \lambda\le 1$ we have $\Pc(\lambda \xi +(1-\lambda)\eta)\le \lambda \Pc(\xi) + (1-\lambda) \Pc(\eta)$,
 \item for $a\in \Rr$ and $\xi\in L^\infty$, $\Pc(\xi +a)=\Pc(\xi) + a$
 \item if $\xi_n\uparrow\xi$ (with $\xi_n,\xi\in L^\infty$) then $\Pc(\xi_n)\rightarrow \Pc(\xi)$.
 \end{enumerate}
 If moreover for all $0\le \lambda\in \Rr$, $\Pc(\lambda \xi)=\lambda \Pc(\xi)$, we call $\Pc$ {\em coherent}.
 \end{defi}
    \begin{rem}
A convex valuation function is a similar concept to a risk measure:
by $\rho(\xi)=\Pc(-\xi)$ we obtain a coherent risk measure (having the Fatou property); alternatively $u(\xi)=-\Pc(-\xi)$ defines a coherent utility function (see \cite{Del} for more details). 
 \end{rem} 
In our setting, the real number $\Pc(\xi)$ may be interpreted as a risk adjusted valuation of the total liability $\xi$, when the company is solvent and liability $\xi$ can be paid out fully at time 1, for all scenarios $\omega\in \Omega$.  This valuation measure is considered exogenous to our analysis; it reflects the view  that insurance premia should be dependent on the whole portfolio of insurance contracts (see Deprez and Gerber \cite{DG}, or B\"uhlmann \cite{Buhl87}). This valuation function will also be instrumental for pricing the default-prone contracts, as will be seen later on.

  Property (1) translates the relationship between liability and premium: when an insurance company takes on future liability, they receive cash (premium) today, hence the positivity of the valuation function in this case. Conversely, premium collected at time 0 corresponds to a liability entry on the insurer's balance sheet, by convention also bearing a positive sign. Even though $\Pc$ is defined on $L^\infty$, in this paper, we will only use as arguments nonnegative random variables, interpreted as possible levels of collective risks forming the liability of an insurance company with a large capital, without default risk.
  The convexity property (2) reflects the principle of diversification. When risks are combined, the overall risk level is no greater than the sum of individual risks. In a competitive insurance market, these diversification benefits are typically shared with policyholders through reduced premiums.   Risk-adjusted valuations are expressed in monetary terms, by property (3), which also ensures that there are no unjustified security loadings: for a non-random
risk, compensation and payment should be exactly equal. Note that in principle, money at time 0 differs from money at a future date; this is addressed through traditional actuarial discounting. For simplicity, we assume here that deflators are already incorporated (hence liability is to be interpreted as discounted liability, risk-free asset value is assumed constant in time, etc).
  The fourth property is a technical continuity requirement. When combined with monotonicity (which follows from the previous properties), we can express this as:
$\Pc(\xi_n)\uparrow \Pc(\xi)$ (see \cite{FDbook}). 
The homogeneity property imposes significant constraints on the valuation function, however, it is automatically verified whenever we impose commonotonicity, a property that we introduce next.
\begin{defi}  We say that two random variables $\xi,\eta$ are {\em commonotonic } if there exists a random variable $\zeta$ as well as two non-decreasing functions $f,g\colon \Rr\rightarrow\Rr$ such that $\xi=f(\zeta)$ and $\eta=g(\zeta)$.
\end{defi}
It is easily seen that two random variables $\xi,\eta$ such that $\xi\le 0,\eta\ge 0$ and $\{\xi<0\}\cap\{\eta>0\}=\emptyset$, are always commonotonic. While convexity of the valuation function $\Pc$ is interpreted as a reward for diversification, the commonotonicity property of $\Pc$ naturally imposes a bound, or limit to diversification: there should not be a reward, in terms of a reduced cumulative valuation, when the components of a portfolio of claims are commonotonic:
\begin{defi} We say that $\Pc\colon L^\infty\rightarrow\Rr$ is a {\em commonotonic valuation function} if for each couple $\xi,\eta$ of commonotonic random variables we have:
\begin{equation}\label{comdef}
\Pc(\xi+\eta)=\Pc(\xi)+\Pc(\eta).
\end{equation}
\end{defi}

Including commonotonicity as an economic principle is considered to be desirable for the purpose of premium calculation or risk measurement in insurance.  Many actuarial models are built on the assumption that the premium principles are commonotonic. We shall also use this assumption in this paper.

To sum up,  in this article we adopt the following framework:
\begin{assumption} In the absence of insolvency risk, the insurer evaluates the total liability using a convex valuation function $\Pc$, (i.e., satisfying all the properties in Definition  \ref{defP}) that is furthermore commonotonic.
\end{assumption}

Commonotonic valuation functions are closely tied to Choquet integration theory: by Schmeidler's representation theorem (Choquet \cite{Choquet}, Schmeidler \cite{Schm}), a monotone functional satisfying the commonotonicity property \eqref{comdef} is a Choquet integral with respect to a monotone set function $w$, and the convexity of $\Pc$ translates into the \emph{submodularity} of this set function. The classical distorted probabilities of the actuarial literature (Yaari \cite{Yaa}, Denneberg \cite{Denn1}) are the standard examples; see Example \ref{exa:distortion}. The systematic study of submodular set functions and Choquet integrals is deferred to Section \ref{sec:Proofs}, where all their properties used in this paper are collected: the remainder of the present section and Section \ref{sec:results} only use the dual representation \eqref{Palter} below.

The property of continuity from below (property  (4) in Definition  \ref{defP}) allows to apply convex duality theory: there is an $L^1(\Pr)$-closed, convex set of probability measures $\Sc$, all of them being absolutely continuous with respect to $\Pr$ and such that, for bounded nonnegative risks $\xi$,   the following representation for $\Pc$ a commonotonic valuation function holds:
\begin{equation}\label{Palter}
\Pc(\xi)=\sup_{\mu\in\Sc}\Er_\mu[\xi]=\int_0^\infty w(\xi>a)da
\end{equation}
where $w:\Fc\to\Rr_+$ is the submodular, normalised ($w(\Omega)=1$) set function representing $\Pc$ provided by Schmeidler's theorem; see Section \ref{sec:Proofs}. (For bounded nonnegative $\xi$, the second expression is an ordinary integral of the decreasing function $x\mapsto w(\xi>x)$.)

For some results, we shall use a more restrictive continuity assumption for $\Pc$, continuity from above:  if $\xi_n\downarrow\xi$ (with $\xi_n,\xi\in L^\infty$) then $\Pc(\xi_n)\rightarrow \Pc(\xi)$.  In this case $\Pc$ can be described by a convex {\it weakly compact} set of probabilities $\Sc\subset L^1$:
$$
\Pc(\xi)=\sup_{\Qr\in\Sc}\Er_\Qr[\xi].
$$
The analysis will not always use the weak compactness property, but to show existence of the later to be defined equilibrium notions, it plays a role. The advantage of being weakly compact is that for each $\xi\in L^\infty$ there is an element $\Qr\in\Sc$ such that $\Pc(\xi)=\Er_\Qr[\xi]$, i.e. the $\sup$ is attained. The elements of $\Sc$ where the supremum is attained form the subgradient of $\Pc$ calculated at the point $\xi$, this set is denoted as $\nabla\Pc(\xi)$.

\medskip

To conclude this sub-section, we emphasise that ---in the absence of insolvency risk---  the problem of pricing individual claims, given a valuation function for the collective risk  is, in essence, a capital allocation problem:

 \begin{rem}[Fair premia: the case without  insolvency]\label{rem:solvencyallocations}
A cooperative game approach for capital allocation was introduced in Delbaen \cite{Pisa}, section 8. It can indeed be used to determine premia, if assuming no risk of insolvency (i.e., whenever equity capital satisfies $\pi_0=||L||_\infty- \Pc(L)$). According to \cite{Pisa}, an allocation is a vector $(\pi_1,...\pi_n)^\top\in \Rr^n_+$ satisfying $\pi_1+\cdots+\pi_n=\Pc(L)$; it is called fair if:
$$
\forall A\in 2^N, \quad \sum_{j\in A} \pi_j\leq \Pc\(\sum_{j\in A}X_j\).
$$If $\Pc$ is coherent and if $\Qr\in\nabla \Pc(L)$, then it is shown that  $\pi_j:= \Er_\Qr[X_j]$ is fair, in the sense above. Below, we generalize this definition, so that it includes the case with insolvency risk.
\end{rem}

\subsection{Fair insurance plans in the presence of insolvency}\label{sec:fairnesssetting}

We extend the definition of fair valuation principles to include defaultable insurance claims.  From the start, we can  remark  that without insolvency, the total premium is given (by using $\Pc$), and the problem is an allocation problem; while in the presence of  insolvency,  it  is already   an issue that the total premium itself is not known and has to be determined. For this reason, we distinguish fairness (that characterises allocations of total premium to individual contracts), and equilibrium, that selects the total premium in a way compatible with fairness, but also matches an insurer's own cost minimisation problem. Existence of solutions is studied in Section \ref{sec:equilibria}. 

\begin{defi}\label{def:fairness}Let $(\Xb, K, \boldsymbol \pi)$ be an insurance plan,  and let  $\Yb^{(\Xb,K)}=(Y^{(\Xb,K)}_1,...,Y^{(\Xb,K)}_n)$ be the corresponding payoff vector, as defined in \eqref{payoff}.  
\begin{itemize}
\item[(i)]The premium $\boldsymbol \pi$ is  said to be a {\em fair premium allocation} (or, in short, {\em fair premium}) if it satisfies: 
\begin{equation}\label{eq:fairallocation}
\forall A\in 2^N, \quad \sum_{i\in A}\pi_i +\Pc\(\sum_{i\in A}(X_i-Y^{(\Xb,K)}_i)\) \leq \Pc\(\sum_{i\in A}X_i\) .
\end{equation}
If the premium allocation is fair, then  $(\Xb, K, \boldsymbol \pi)$  is said to be a {\em fair insurance plan}.
\item[(ii)]We say that  $\boldsymbol \pi$ is an {\em equilibrium premium allocation}, if $\boldsymbol \pi$ is fair and satisfies:  for every insurance plan $(\Xb, K,  \bar{\boldsymbol \pi})$,
$$
 \bar{\boldsymbol \pi }\text{ fair } \Rightarrow \sum_{i\in N}\pi_i\geq\sum_{i\in N}\bar \pi_i. 
$$In this case, $(\Xb, K, \boldsymbol \pi)$ is called an {\em equilibrium insurance plan.}
\end{itemize}
\end{defi}

Let us now give some  economic interpretation for the definition above.  

The inequalities in (\ref{eq:fairallocation}) are a transcription of the tradeoffs in place for any group of agents $A$, in terms of two alternative options at their disposal:  
\begin{itemize}
\item[(i)] buy insurance contracts as part of the defaultable insurance plan $(\Xb, K, \boldsymbol \pi)$, then (re-)insure the default losses incurred by the group $A$, by buying additional default-free re-insurance contracts;  versus 
\item[(ii)] buy a grouped default-free insurance  (in this case, all members of the group $A$ reject the proposed defaultable insurance plan). 
\end{itemize}
If the premium allocation is fair,  any  subgroup  $A$ of insured agents considers the first option  not to be a worse deal than the second option, in the sense that it is not more costly. Note that both options lead to identical aggregate payoff for the group $A$ of insured agents at time 1, in particular for the first option, a re-insurance contract fully covers the losses in insolvency.  The concept of an equilibrium insurance plan, brings  the insurer into the game. The actions of the insurer consist in proposing an insurance plan.   In an equilibrium the premia paid by the insured are such that the input of equity capital is minimized by the shareholder, under premium fairness constraints. This is consistent with only weak specifications of agents' preferences, namely monotonicity: the insured and the insurer are cost minimisers.

\begin{rem}
The notion of {\em fairness} refers to equality of treatment among the insured. For instance $\pi_i=0$ for $i=1,\ldots,n$ are fair premia according to our definition; however an insurance plan with null premia will not be implemented, as it will not constitute an equilibrium. The incentive of the insurer is to make the insured pay the highest possible premium; in equilibrium it is mitigated by outside default-free insurance options of the agents and possibilities to form coalitions for risk sharing. In such a way, the insured and the shareholders each contribute --- in a fair way --- to the needed capital $K$.
\end{rem}

Fairness of the  premium allocations can be written in the language of cooperative (or coalitional) games. A coalition is a group of players $A\subset N$, where $N$ is the set of players. We refer to $N$ as the grand coalition. Every coalition $A$ has a cost $c(A)$, for $c:2^N\to \mathbb R$ defined as
\begin{equation}\label{eq:costfunction}
c(A):=\Pc\(\sum_{i\in A}X_i\) -\Pc\(\sum_{i\in A}(X_i-Y^{(\Xb,K)}_i)\).
\end{equation}
Then, $(N, 2^N,c)$ represents a cost game. $\boldsymbol \pi$ is an equilibrium if it is a solution of the problem:
$$
\max_{\boldsymbol \pi\in \mathbb R_+^n} \sum_{i\in N}\pi_i
$$
under the ``fairness constraints'' (\ref{eq:fairallocation}):
\begin{equation}\label{eq:fairallocationBis}
\sum_{i\in A}\pi_i\leq c(A),\quad \forall A\subset N.
\end{equation}
Under an additional ``efficiency condition'':
\begin{equation}\label{eq:sumalloc}
\sum_{i\in N}\pi_i= c(N),
\end{equation}
a premium  allocation $\boldsymbol \pi$ is fair if and only if it belongs to the core of the cost game  $(2^N,c)$. The core contains all allocations within the grand coalition that withstand the pressures imposed by the opportunities of each coalition.

A cost game is called convex\footnote{It is more usual to encounter games in characteristic form. The characteristic form game is based on a characteristic function $v$,  obtained from $c$ via the ``conjugate transform'': $v(S):=c(N)-c(N\setminus S)$; $v$ expresses value (or profit) and the players aim to maximise, while $c$ measures costs that players intend to minimise. As we study cost allocation, we use a cost function $c$. We refer to the game $c$ being convex if and only if $v$ is convex.  All concepts from profit games can easily be translated to the cost setting via the conjugate transform.} if it satisfies submodularity, i.e., $c(A)+c(B)\geq c(A\cup B)+ c(A\cap B)$; it is well known that convex games have non-empty cores (Shapley \cite{Sha65}). In our case however, it can be easily checked that  $(2^N,c)$ is not convex in general. Consequently it is not clear  that it has a non-empty core. For that reason, at this point we do not impose the efficiency condition \eqref{eq:sumalloc} for fairness. Instead, we allow the shareholder contribution to be adjusted to ensure feasibility of the system \eqref{eq:fairallocationBis}. 

A main result of this paper is to prove that the core of the game  $(2^N,c)$ is non-empty and characterise some of its elements, under the stronger continuity assumption. The equality \eqref{eq:sumalloc} will arise as an equilibrium outcome.

\section{Main results}\label{sec:results}

Our first result determines the upper bound for the  total premia in fair insurance plans.  We recall the standing assumptions that $\Pc$, having scenario set $\Sc$, is commonotonic and continuous from below.
\begin{prop}
Let $(\Xb, K,\boldsymbol \pi)$ be a fair insurance plan. Then, the  equity capital satisfies:
\begin{equation}\label{equityfair}
\pi_0\geq -\Pc\(-(K-L)^+\)
\end{equation}
and  the  total premium satisfies:
\begin{equation}\label{premiafair}
\sum_{i=1}^n\pi_i \leq  \Pc(K\wedge L).
\end{equation}
\end{prop}
\begin{proof}
 By taking $A=\{1,...,n\}$ in (\ref{eq:fairallocation}), we obtain:
$$
\sum_{i=1}^n \pi_i +\Pc\((L- K)^+\)\leq \Pc(L),
$$
and using commonotonicity of $L\wedge K$ and $(L-K)^+$ we obtain:
$$
\sum_{i=1}^n \pi_i \leq \Pc(L\wedge K).
$$
Using the equality $\sum_{i=0}^n\pi_i=K$, we obtain the following lower bound for the equity capital:
$$
\pi_0\geq K+\Pc\((L-K)^+\)-\Pc(L)=\Pc\((L-K)^+\)-\Pc(L-K)=-\Pc(-(L-K)^-).
$$
This shows that, under fairness, the contribution of the shareholders is at least equal to the utility of the possible gains going to the shareholders.
\end{proof}
\begin{rem}
If $\Pc$ were not commonotonic, higher equity capital might be needed. Indeed,
$$
\pi_0\geq \Pc\((L-K)^+\)-\Pc(L-K)\ge -\Pc(-(L-K)^-).
$$
\end{rem}
\begin{rem} Under fairness, we obtained that $\pi_0\ge \inf_{\Qr'\in \Sc}\Er_{\Qr'}[(K-L)^+]$. Since in equilibrium the contribution of the shareholders is minimised it is to be expected that we then get equality. Indeed, this is proved below, in Theorem \ref{prop:Main1}. 
\end{rem}

Below we state one of the main results of this paper. The proof requires some additional theoretical development, carried out in Sections \ref{sec:Proofs} and \ref{sec:equilibria}.   

\begin{theo}\label{prop:Main1}Assume $\Pc$ is continuous from above. Let $\Qr\in\nabla \Pc(L)$. Assume that 
$$
\pi_i=\Er_\Qr[Y^{(\Xb,K)}_i],\quad  \forall i\in N.
$$
Then, $(\Xb, K, \boldsymbol\pi)$  is an equilibrium insurance plan. The corresponding equity capital  is given by
$$
\pi_0=\Er_\Qr[(K-L)^+]=\inf_{\Qr'\in \Sc}\Er_{\Qr'}[(K-L)^+]=  -\Pc\(-(L-K)^-\).
$$
\end{theo}
\begin{proof}
Theorem \ref{lem1} and Remark \ref{remf}, both established in Section \ref{sec:equilibria}, imply that $\boldsymbol \pi$ defined above is fair; one can also verify that  $\pi_0=K-\varphi_K(L)= -\Pc\(-(K-L)^+\)$, hence, the lower bound \eqref{equityfair} of the equity capital is reached. Thus, $\boldsymbol \pi$  is an equilibrium premium allocation.
\end{proof}

\begin{rem}What happens if there is no insolvency risk? If  $K\geq L$ a.s., then  we have $X_i=Y_i$ and the inequalities \eqref{eq:fairallocation} write:
\begin{equation}\label{eq:fairallocationstandard}
\sum_{i\in A}\pi_i \leq \Pc\(\sum_{i\in A}X_i\)\quad A\subset N.
\end{equation}
By taking $A=N$, we obtain $\sum_{i\in N}\pi_i  \leq \Pc\(L\)$. If we impose equality, then this definition of fairness corresponds to the one proposed in  Delbaen \cite{Pisa} (see also Remark \ref{rem:solvencyallocations}). Theorem \ref{prop:Main1} shows how to take into account the underlying exposure of an agent to the default risk of the insurance firm, whenever this risk is present. In the case of equilibrium, we get  for $\Qr\in\nabla \Pc(L)$, $\Er_\Qr(K-L)=\pi_0$ since $K\ge L$ \as. Changing the already high $K$ to an even  higher level $K+a$ will not change the premia paid by the insured and will increase the contribution of the shareholders to $\pi_0+a$, as expected.
\end{rem}
\begin{rem}
As the valuation function $\Pc$ is commonotonic, we have $\nabla \Pc (L)\subset \nabla \Pc(-(L-K)^-)$. Hence, the theorem above implies that in equilibrium, there is a unique value for the equity. Indeed, $\pi_0=\Er_\Qr[(K-L)^+]$ is independent of the element $\Qr\in \nabla \Pc(L)$. \end{rem}

	In Section \ref{sec:equilibria}, we assume $\pi_0=-\Pc\(-(K-L)^+\)$ and prove that there exist fair allocations.   

\section{Submodular set functions and Choquet integration}\label{sec:Proofs}
Sections \ref{sec:model} and \ref{sec:results} used the valuation function $\Pc$ only through its defining properties and the dual representation \eqref{Palter}. This section develops the structure behind that representation, on which all our proofs rest. Recall from Subsection \ref{sec:defaultfree} that, by Schmeidler's representation theorem (Choquet \cite{Choquet}, Schmeidler \cite{Schm}), a monotone functional satisfying the commonotonicity property \eqref{comdef} is a Choquet integral with respect to a monotone set function $w:(\Omega,\mathcal F)\to \mathbb R_+$, $w(\emptyset)=0$, where the Choquet integral of a measurable function $\xi$ is defined as:
$$
\int\xi dw :=\int_{-\infty}^0\left(w (\xi>x)-w(\Omega)\right)dx+\int_0^\infty w (\xi>x)dx.
$$
Convexity of the functional translates into \emph{submodularity} of the representing set function $w$, that is, property \eqref{eq:submodularity} below; submodularity is sometimes named in the literature strong subadditivity, or the 2-alternating property, and it can be interpreted as concavity of the set function (see Lemma \ref{lem:dimreturns}). The use of Choquet integration as premium principle was emphasized by Denneberg \cite{Denn1}, who was inspired by the pioneering work of Yaari \cite{Yaa}.

\begin{exa}\label{exa:distortion}  If $f:[0,1]\to[0,1]$ is a concave, increasing  function, $f(0)=0$, $f(1)=1$, then $w:=f \circ \Pr$ is a submodular set function, typically called distorted probability in the actuarial literature; distorted probabilities can be seen as particular examples fitting in the framework of this paper.
\end{exa}

In the following, we first recall some definitions, together with some known results on submodular set functions and Choquet integrals (see Denneberg \cite{Denn1} for the commonotonic case and Delbaen \cite{Pisa}, \cite{FDbook} for the coherent case) that will be instrumental later on: diminishing returns, chain properties, the projection theorem and the greedy algorithm for subgradients in a discrete $\Omega$. We then establish, in Subsection \ref{sec:auxresults}, several new auxiliary results --- Theorems \ref{theor: represQ}, \ref{theo:conditioning} and \ref{thmXY} --- which are the key ingredients of the proofs given in Section \ref{sec:equilibria}. The reader willing to take these auxiliary results for granted may proceed directly to Section \ref{sec:equilibria}.

\subsection{Some key properties of submodular set functions}
In this subsection, $(\Omega,\Fc,\Pr)$ is a probability space and $w:\Fc \to \Rr_+$ is a monotone, submodular function, absolutely continuous with respect to $\Pr$,  i.e., satisfying:
\begin{align}\label{eq:submodularity}
& w(A\cup B)+w(A\cap B)\leq w(A)+w(B),\; \forall A, B\in \Fc,\\
& \Pr(A)=0\Longrightarrow w(A)=0{\color{red},}\\
& w(A)\leq w(B),\; \forall A, B\in \Fc \text{ with } A\subseteq B;
\end{align}it is called normalised if $w(\Omega)=1$.

\begin{defi}The core of $w$ is defined as:
$$
\Cc(w)=\{\alpha:(\Omega, \Fc) \to [0,w(\Omega)]\;|\; \alpha \text{ additive measure},\; \alpha\leq w; \alpha(\Omega)=w(\Omega)\}.
$$
\end{defi}
Most of the time $w$ will be normalised in which case the core consists of finitely additive probabilities. The core is a subset of the dual $\ba(\Omega,\Fc,\Pr)$ of $L^\infty$. For the weak$^*$ topology it is a compact convex set.  With a submodular function we can associate a convex game, $v$, defined as $v(A)=w(\Omega)-w(A^c)$. The theories of submodular functions and of convex games are therefore the same.

In some applications  we are more interested in the sigma additive elements of the core. We define the sigma core as 
$$
\Cc_\sigma(w)= \big\{\alpha:(\Omega,\Fc)\to \Rr_+\big |\; \alpha \text{ sigma-additive measure},\; \alpha\leq w; \alpha(\Omega)=w(\Omega)\big \}=\Cc(w)\cap L^1.
$$
The study of the sigma core was initiated by Kannai \cite{Kannai}, Kindler \cite{Kindler} and Parker \cite{parker} and  for submodular functions we have that $\Cc_\sigma$ is weak$^*$ dense in $\Cc$ if and only if $w$ is continuous from below, i.e. $A_n\uparrow A$ is an increasing sequence of elements of $\Fc$ with union $\cup_nA_n=A$ then $w(A_n)\uparrow w(A)$ (see Theorem 44, Delbaen \cite{FDbook}). 

Schmeidler \cite{Schm71} observed that $\Cc(w)=\Cc_\sigma(w)$ if and only if $w$ is continuous from above, i.e., if $A_n\downarrow A$ is a decreasing sequence of elements of $\Fc$ with intersection $\cap_nA_n=A$ then $w(A_n)\downarrow w(A)$.  For this it is already sufficient that the property holds when $A=\emptyset$. In that case $\Cc$ is a weakly compact set of $L^1$. 

We  now recall and extend some well known properties of submodular functions and their relation to the core.  The first result is a kind of concavity theorem for submodular functions.

 \begin{lemma}[Diminishing returns for submodular functions]\label{lem:dimreturns} If   $A,B, E \in \mathcal F$, with $B\subset A$ and $E\cap A=\emptyset$, then:
\begin{equation}\label{dimreturns}
w(B\cup E)-w(B)\ge w(A\cup E)-w(A).
\end{equation}
\end{lemma}

\begin{lemma}[Chain property for submodular functions, Delbaen \cite{FDbook}]\label{lemChain}
 If $\mathcal A\subset \mathcal F$ is totally ordered, there exists  $\alpha\in\Cc(w)$, satisfying:	
\begin{align}\label{eqchaina}
\alpha(A) &=w(A) ,\text{ for all }A\in \mathcal A.
\end{align}
If $w$ is continuous from below and if $\Ac$ is an increasing sequence, $A_n;n\ge 1$, together with its limit $\cup_n A_n=A$ there is $\Qr\in\Cc_\sigma$ with $\Qr[A_n]=w(A_n)$  for all $n$ and consequently also $\Qr[A]=w(A)$.
\end{lemma}

For any $X\in L^\infty_+(\Omega,\Fc,\Pr)$ and when $w$ is normalised, we denote:
$$
\Pc(X)= \int_0^\infty w(X>a)da= \int_0^\infty w(X\ge a)da.
$$ 
It was proved by Dellacherie \cite{Dellacherie_prolongements} (referring to Choquet \cite{Choquet} \S 54.2, p. 289) that for a submodular function $w$ and for $X\in L^\infty_+$:
$$
\Pc(X)=\sup \{ \alpha (X)\mid \alpha \in \Cc(w)\}.
$$
Furthermore Dellacherie proved that $\Pc$ is commonotonic (using  French terminology). Since the core is weak$^*$ compact, the supremum is a maximum and the subgradient of $\Pc$ is precisely the set
$$
\nabla\Pc(X)=\{\alpha\in\Cc(w)\mid \alpha(X)=\Pc(X)\}.
$$
In case $w$ is continuous from above $\nabla\Pc$ is a non empty set of probability measures. The converse also holds but this non trivial result is not used in our paper. If $w$ is only continuous from below, then for some $X\in L^\infty_+$, the subgradient might only contain additive measures, meaning $\nabla\Pc(X)\cap L^1=\emptyset$. See \cite{Del}, \cite{FDbook} for more details.
\begin{lemma}[Projection Theorem, Delbaen \cite{Delbaen74}, Section 3]\label{prop:projection} If $w$ is submodular and if $\Ac$ is a subalgebra of $\Fc$ then
\begin{align*}
&\left \{\alpha\!\restriction_{\Ac}\;\mid\; \alpha\in\Cc(w)\right\}\\
&=\left \{\beta:\Ac \to [0,w(\Omega)]\;|\; \beta \text{ additive measure},\; \text{ for all }A\in\Ac, \beta(A)\leq w(A); \beta(\Omega)=w(\Omega)\right \}.
\end{align*}

\end{lemma}

\begin{lemma}\label{lem:nablaexpression} If $\Pc$ is continuous from above then for  $X \in L^\infty_+$:
\begin{align}\label{nablaexpression}
\nabla \Pc(X)&= \{ \Qr\in \mathcal \Cc(w)\;|\; \;  \Qr[X\geq x]= w(X\geq x)\;  \text{for almost all } x\geq 0\}\\
\quad &= \{ \Qr\in \mathcal \Cc(w)\;|\; \;  \Qr[X>x]= w(X>x)\;  \text{for almost all } x\geq 0\}.
\end{align}
\end{lemma}

\begin{exa}\label{ex:discrete}Assume  $\Omega=\{1,...,M\}$ and $\mathcal F=2^\Omega$. Let $X$ be a random variable,  taking the values $x_1>x_2>...>x_n$ (implicitly, $n\leq M$).  Denote $A_k:=\cup_{\ell=1}^{k}\{X=x_\ell\}$, so that $(A_k)$ is a chain. Let
$$
m_1=w(A_1),\; m_k:=w\left(A_k\right) - w\left(A_{k-1}\right),\; k=1,...,n.
$$An application of Lemma \ref{lem:nablaexpression}  gives:
$$
\mu\in \nabla \Pc(X) \Longleftrightarrow \mu (X=x_k)=m_k \text{ for } k=1...,n.
$$ If $n<M$, this  characterisation  does not specify how $\mu\in \nabla \Pc(X)$ allocates mass to each atom of $\Omega$. But something can also be said about this aspect. Indeed, with $\mu\in \nabla \Pc(X)$ one can associate a finer chain $(B_k)$ containing $(A_k)$ and  using all atoms of $\Omega$ one by one --- i.e. , $B_k\setminus B_{k-1}$ are atoms and $\cup_k B_k=\Omega$ --- such that $\mu$ coincides to  $w$, along the chain $(B_k)$.  This construction is made rigorous in the next lemma.
\end{exa}
In decision theory, the construction below is known as the polymatroid
\emph{greedy algorithm} (Edmonds~\cite{edmonds1970}).
\begin{lemma}[Greedy algorithm, Edmonds~\cite{edmonds1970}]\label{lem:discreteordering}
Let $\Omega=\{1,\ldots,m\}$ and $\mathcal F=2^\Omega$.  For a permutation
$\pi=(\pi_1,\ldots,\pi_m)$, set $S_j^\pi:=\{\pi_1,\ldots,\pi_j\}$ and
$$
 \Qr^\pi(\pi_j):=w(S_j^\pi)-w(S_{j-1}^\pi),\qquad j=1,\ldots,m.
$$
Then $\Qr^\pi\in\Cc(w)$.  If $X$ is a random variable and $\pi$ orders the values of $X$ in decreasing
order, then $\Qr^\pi\in\nabla\Pc(X)$.  
Conversely, every extreme point of
$\nabla\Pc(X)$ is obtained from such a compatible ordering.
\end{lemma}

\subsection{Auxiliary results}\label{sec:auxresults}
\begin{lemma}[Pasting along a common set]\label{lem:pasting}
Let $w$ be a submodular function $w:\Fc\rightarrow \Rr_+$ that is continuous from below and normalised. Let $E\in\mathcal F$ and let $\Qr_1,\Qr_2\in\Cc_\sigma(w)$ satisfy
\begin{equation}\label{eq:Etight}
 \Qr_1(E)=\Qr_2(E)=w(E).
\end{equation}
Then the probability measure
$$
 \overline \Qr:=\Qr_2|_E+\Qr_1|_{E^c}
$$
belongs to $\Cc_\sigma(w)$.
\end{lemma}

\begin{proof}
Fix $B\in\mathcal F$.  Since
$\Qr_2\in\Cc(w)$,
$$
 \Qr_2(B\cap E)\le w(B\cap E).
$$
Moreover, \eqref{eq:Etight}  gives
$$
 \Qr_1(B\cap E^c)=\Qr_1\(E\cup (B\cap E^c)\)-\Qr_1(E)
 \le w(E\cup D)-w(E).
$$
Diminishing returns \eqref{dimreturns} implies
$$
 w(E\cup (B\cap E^c))-w(E)\le w((B\cap E)\cup (B\cap E^c))-w(B\cap E).
$$
Consequently,
$$
 \overline \Qr(B)
 =\Qr_2(B\cap E)+\Qr_1(B\cap E^c)
 \le w(B\cap E)+w\((B\cap E\)\cup (B\cap E^c))-w(B\cap E)=w(B).
$$
Finally,
$
 \overline \Qr(\Omega)=\Qr_2(E)+\Qr_1(E^c)=w(E)+1-w(E)=1.
$
Thus $\overline \Qr\in\Cc(w)$, and it is sigma-additive by construction.
\end{proof}

We now establish a few new results, which will be used in the proofs of Section \ref{sec:equilibria}.

\begin{theo}\label{theor: represQ} Let $w$ be a submodular function $w\colon \Fc\to \Rr_+$, continuous from below.
Let $(E_k)_{k\geq 1}\subset \Fc$ be a partition of $\Omega$ and let $A_k=\cup_{\ell=1}^{k}E_\ell$, $A_0:=\emptyset$, so that $\Ac:=(A_k)_{k\geq 0}$ is an increasing chain with $\cup_k A_k=\Omega$. 
We consider a family of set functions $w_k:E_k\cap \mathcal F \to [0,w(A_{k})-w(A_{k-1})]$ defined for $ k=1,...$ as
\begin{alignat*}{2}
w_k(B):=& w(A_{k-1 }\cup B)-w(A_{k-1}),\quad& B\subset E_k.
\end{alignat*} Then each $w_k$ is submodular. If $\alpha_k\in \Cc(w_k)$ $\forall k$, then the set function:
\begin{equation}\label{eq:QQk}
\alpha(A):= \sum_{k\geq 1}\alpha_k(A\cap E_k), \quad A\in\mathcal F
\end{equation}satisfies: i) $\alpha\in \mathcal \Cc(w)$, ii) for each $k$ we have $\alpha(A_k)=w(A_k)$ and iii) if each $\alpha_k\in\Cc_\sigma(w_k)$ then also $\alpha\in\Cc_\sigma(w)$.
\end{theo}
\begin{proof}
This is a generalisation of Lemma 19 in Delbaen \cite{FDbook}.  Let $B,C\subset E_k$. Using submodularity of $w$:
\begin{align*}
w_k(B\cup C)&= w(A_{k-1}\cup B\cup C)-w(A_{k-1})\\
&\leq w(A_{k-1}\cup B)+w(A_{k-1}\cup  C)-w(A_{k-1}\cup (B\cap C))-w(A_{k-1})\\
&= w_k(B)+w_k(C)-w_k(B\cap C).
\end{align*}This shows that $w_k$ is submodular, hence  $\Cc(w_k)\neq \emptyset$, and obviously also continuous from below. Also $w_k(A)=\max_{\beta_k\in\Cc(w_k)}\beta_k(A)$. Consider the set function defined in \eqref{eq:QQk}. It is easy to verify that $\alpha$ is  (finitely) additive. Furthermore, for $\ell\geq 1$, 
 $$
 \alpha(A_\ell)= \sum_k \alpha_k(A_\ell\cap E_k)= \sum_{k\leq \ell} \alpha_k(E_k)= \sum_{k\leq \ell} w(A_k)-w(A_{k-1})= w(A_\ell).
 $$
 This also shows that $\alpha(\Omega)=\lim_\ell \alpha[A_\ell]=\lim_\ell w(A_\ell)=w(\Omega)$, since $w$ is continuous from below. To  show that $\alpha\in\mathcal C(w)$, it only remains to show 
\begin{equation}\label{eq:Qrepr}
\alpha (B)\leq w(B),\quad \forall B\in\mathcal F.
\end{equation} We consider a sequence $(B_n)$ satisfying $B_n\subset E_n$,  $\forall n$ and prove by induction  that for any $n\geq 1$, it holds:
\begin{equation}\label{eq:indH}
\alpha \(\bigcup_{k=1}^n B_k\)\leq w\(\bigcup_{k=1}^n B_k\).
\end{equation}We have that $\alpha(B_1)=\alpha_1(B_1)\leq w_1(B_1)=w(B_1)$, as $\alpha_1\in\mathcal \Cc(w_1)$ by assumption. Assume that \eqref{eq:indH} holds. Then, 
\begin{align*}
\alpha\left(\bigcup_{k=1}^{n+1}B_k\right)&= \sum_{k=1}^n\alpha_k(B_k) + \alpha_{n+1}(B_{n+1}) = \alpha\(\bigcup_{k=1}^n B_k\)+ \alpha_{n+1}(B_{n+1})\\
& \leq w\(\bigcup_{k=1}^n B_k\) + \alpha_{n+1}\(B_{n+1}\)\\
&\le w\left(\bigcup_{k=1}^n B_k\right)+ w\left (\left(\bigcup_{k=1}^n E_k \right )\bigcup B_{n+1}\right ) -  w\left (\bigcup_{k=1}^n E_k \right )\\
&\le w\left(\bigcup_{k=1}^n B_k\right)+ w\left (\left(\bigcup_{k=1}^n B_k \right )\bigcup B_{n+1}\right ) -  w\left (\bigcup_{k=1}^n B_k \right ),\text{ by \eqref{lem:dimreturns}}\\
& \leq  w\left (\bigcup_{k=1}^{n+1} B_k \right ),
\end{align*} 
Finally, for any $B\in \mathcal F$, let $B_k:=B\cap E_k$, so that $B=\bigcup_k B_k$. Then, taking limits in \eqref{eq:indH} as $n$ tends to infinity, and using continuity from below, leads to \eqref{eq:Qrepr}. Hence we have shown that $\alpha\in\Cc(w)$. The statement about sigma additive elements can be proved using increasing sequences of sets.
\end{proof}

\begin{theo}\label{theo:conditioning}
Assume $w$ is normalised and continuous from above.
 Let $X,Y$ be two nonnegative bounded random variables, $X$ taking values $\{x_k,k\in\{1,...,n\}\}$ with $0\le x_k <  x_{k+1}$, $k\in\{1,...,n-1\}$.  There exists a probability measure $\Qr^{Y|X}\in\nabla\Pc(X)$, satisfying: for all $y\geq 0$,
\begin{align}\label{eqQY|X}
\Qr^{Y|X}(Y\geq y)&\;=\;\sum_{k=1}^n \Big[w\big (\{X>x_k\}\cup \left(\{X=x_k\}\cap\{Y\geq y\}\right) \big)-w\(\{X>x_k\}\)\Big]\\\label{ineqQY|X}
&\;= \; \max_{\Qr\in \nabla \Pc(X)}\Qr(Y\geq y).
\end{align}
\end{theo}

\begin{proof} Denote $E_{k}=\{X=x_k\}$ and $A_k= \cup_{l=k}^nE_l=\{X\ge x_k\}$, with the convention $A_{n+1}:=\emptyset$. Since the values $x_k$ are increasing in $k$, the sequence $(A_n,A_{n-1},\dots,A_1)$ is the increasing chain generated by the partition $(E_n,E_{n-1},\dots,E_1)$, enumerated in decreasing order of the values of $X$. Let $(w_k)$ be the family of set functions associated with this enumeration of the partition, as in Theorem \ref{theor: represQ}; in the present notation,
$$
w_k(B)=w(A_{k+1}\cup B)-w(A_{k+1}),\qquad B\subset E_k,\ B\in\Fc.
$$
If $\beta_k\in\Cc(w_k)$ then the pasting $\beta$ as in \eqref{eq:QQk} is in $\nabla\Pc(X)$ since $\beta(X\ge x_k)=w(A_k)$. As a general remark we can say that by Example \ref{ex:discrete} or more generally by Lemma \ref{lem:nablaexpression}, $\beta\in\Cc(w)$ is in $\nabla\Pc(X)$ if and only if $\beta(X\ge x_k)=w(X\ge x_k)$ or what is the same $\beta(E_k)=w(A_k)-w(A_{k+1})$. Conversely every element $\beta\in \nabla\Pc(X)$ is the pasting of its restrictions $\beta_k=\beta(E_k\cap \Fc)$.  Indeed $\beta(E_k)=w(A_k)-w(A_{k+1})$ and for every $B\subset E_k$ we have $\beta(B)=\beta(B\cup A_{k+1})-\beta(A_{k+1}) \le w(A_{k+1}\cup B) - w(A_{k+1})=w_k(B)$. We therefore can write $\nabla\Pc(X)=\sum_k\Cc(w_k)$ which implies
$$
\max_{\Qr\in\nabla\Pc(X)}\Qr(Y)=\sum_k\max_{\beta_k\in\Cc(w_k)}\beta_k(Y).
$$
Let us note that all the sets involved, $\nabla\Pc(X),\Cc(w_k)$, are weakly compact subsets of $L^1$ and hence all suprema are maxima.
Let $\alpha_k\in \Cc(w_k)$, satisfying $\alpha_k(Y)=\max_{\beta\in\Cc(w_k)}\beta(Y)$.  Define $\Qr^{Y|X}$ as the pasting of the measures $\alpha_k$, as in \eqref{eq:QQk}, ensuring $\Qr^{Y|X}\in\nabla\Pc(X)$. For every $y\ge 0$ we have
$$
\Qr^{Y|X}(Y\ge y) =\sum_k\alpha_k(Y\ge y)=\sum_kw_k(Y\ge y)=\sum_k\max_{\beta_k\in\Cc(w_k)}\beta_k(Y\ge y)=\max_{\Qr\in\nabla\Pc(X)}\Qr(Y\ge y).
$$
\end{proof}

\begin{theo}\label{thmXY}
Let $X$ and $Y$ be two nonnegative, bounded random variables, and let $Z:=XY$. Then, there exists $\Qr_Z\in \nabla \Pc(Z)$, so that for every  $\Qr\in \nabla \Pc(X)$  and for all $ y\geq 0,\;$
\begin{align*}
 \Qr_Z(Y\leq y)\leq \Qr(Y\leq y),
\end{align*}
consequently,
\begin{align*}
 \Er_{\Qr_Z}[Y]\geq \max_{\Qr\in\nabla\Pc(X)}\Er_{\Qr}[Y].
\end{align*}
\end{theo}

\begin{proof}
We first suppose that there is $\varepsilon>0$ such that $X\ge\varepsilon$ \as.  Without loss of generality, we assume that both $X$ and $Y$ are $[0,1]$-valued.  
As $0\leq Y\leq 1$, it follows that $Z:=XY\leq X$.   
We will approximate $X,Z$ and consequently $Y$ with random variables that take only a finite number of values, in order to apply Theorem \ref{theo:conditioning}. Afterwards we use a convergence result to complete the proof of the theorem. Intermediate steps are put in lemmata.

\noindent {\it Step1. Finite-valued approximations.}
For each $n$ we define
$$
X^{(n)}:=\frac{\lceil 2^n\,X\rceil}{2^{n}}; \quad Z^{(n)}:=\frac{\lceil 2^n\,XY\rceil}{2^n};\quad Y^{(n)}=\frac{Z^{(n)}}{X^{(n)}} \,.
$$
It is clear that $0\le Z\le Z^{(n)}$, $\varepsilon\le X\le X^{(n)}$, $Z^{(n)}\le X^{(n)}$, $Y^{(n)}\le 1$, $Z^{(n)}-Z\le 2^{-n}$, $X^{(n)}-X\le 2^{-n}$. The random variables $Z^{(n)}$ and $X^{(n)}$ take values in the set of dyadic numbers. It is also easily seen that
$$
\left|Y^{(n)}-Y\right|\le \frac{2^{-(n-1)}}{\varepsilon^2}.
$$
Clearly $Z^{(n)}\downarrow XY$, $X^{(n)}\downarrow X$ and $Y^{(n)}\rightarrow Y$ in $L^\infty$ (but we will only need an \as convergence).

\begin{lemma}\label{lem:subgrinter} We have the following properties:
\begin{align*}
\bigcap_n\nabla \Pc(Z^{(n)})&=\nabla \Pc(Z),\\
\bigcap_n\nabla \Pc(X^{(n)})&=\nabla \Pc(X).
\end{align*}
For every sequence $\Qr_n\in \nabla \Pc(Z^{(n)}); n\ge 1$ all weak limit points are in $\nabla \Pc(Z)$.
\end{lemma}
\begin{proof} The proofs for $X$ and $Z$ are the same so we only prove the statement for $X$. The probability measure $\Qr\in\Sc$ (the scenario set of $\Pc$ which is also the core of $w$) is in $\nabla \Pc(X)$ if and only if for all $a > 0$ we have $\Qr[X>a]=w(X>a)$. For each $n$ we have $\Qr\in \nabla \Pc(X^{(n)})$ if and only if for each natural number $k\ge 1$ we have $\Qr[X^{(n)}\ge k2^{-n}]=w(X^{(n)}\ge k2^{-n})$. This already shows that the intersection is a decreasing intersection. But the set $\{X^{(n)}\ge k2^{-n}\}=\{X>(k-1)2^{-n}\}$. Hence $\Qr\in \nabla \Pc(X^{(n)})$ if and only if $$\Qr[X^{(n)}\ge k2^{-n}]=\Qr[X^{(n)}> (k-1)2^{-n}]=\Qr[X> (k-1)2^{-n}]=w(X>(k-1)2^{-n}).$$
This already shows that 
$$
\bigcap_n\nabla \Pc(X^{(n)}) \supset \nabla \Pc(X).
$$
Suppose now that $\Qr\in \bigcap_n\nabla \Pc(X^{(n)}) $.  Then for all $n$ and all $k\ge 0$ we have that $\Qr[X> k 2^{-n}]=w(X> k 2^{-n})$. The density of the dyadic numbers and the continuity of $w$ from above then implies that for all $a\ge 0$, $\Qr[X> a]=w(X> a)$. This means $\Qr\in\nabla\Pc(X)$.

The statement on the limit points is seen as follows. For every $n$ we have that all the points $\Qr_k;k\ge n$ are in the convex closed set $\nabla\Pc(Z^{(n)})$.  Hence all limit points are also in $\nabla\Pc(Z^{(n)})$.  Therefore the limit points are in $\bigcap_n\nabla \Pc(Z^{(n)})=\nabla \Pc(Z)$.
\end{proof}

In the next two lemmata we fix $y> 0$ and use the following notation:
$$
A=\{Y^{(n)}<y\},\qquad B=\{Y^{(n)}\geq y\};
$$ for a nonnegative random variable $V$ taking values in a finite set $\{v_1<\dots<v_m\}$, we set, for $j\in\{1,\dots,m\}$,
$$
A^V_j =\{V>v_j\}\cap A,\qquad B^V_j=\{V>v_j\}\cap B,\qquad A^V_0=A,\qquad B^V_0=B,
$$
and let
$$
\Gamma_V:= \sum_{j=1}^{m}\Bigl (w\big(A^V_j\cup B^V_{j-1}\big)- w\big(A^V_j\cup B^V_{j}\big)\Bigr).
$$
Since $A^V_j\cup B^V_j=\{V>v_j\}$ and $A^V_j\cup B^V_{j-1}=\{V>v_j\}\cup\big(\{V=v_j\}\cap\{Y^{(n)}\ge y\}\big)$, Theorem \ref{theo:conditioning}, applied with the values of $V$, provides a probability $\Qr^{Y|V}\in\nabla\Pc(V)$, not depending on $y$, with
\begin{equation}\label{eq:GammaMax}
\Qr^{Y|V}\big(Y^{(n)}\ge y\big)\;=\;\Gamma_V\;=\;\max_{\Qr\in\nabla\Pc(V)}\Qr\big(Y^{(n)}\ge y\big).
\end{equation}
Two elementary remarks will be used repeatedly. First, $\Gamma_V$ is unchanged if $V$ takes values in a strict subset of $\{v_1,...,v_m\}$: a threshold $v_j$ for which  $\{V=v_j\}= B^V_{j-1}\setminus B^V_j=\emptyset$ produces a zero term in the sum. In particular, when two variables are compared below, both sums are indexed by the union of their value sets. Second, $\Gamma_{aV}=\Gamma_V$ for every constant $a>0$, because by positive homogeneity of $\Pc$ we have $\nabla \Pc(V)= \nabla \Pc(aV)$.

\begin{lemma}\label{lem:promotion}
Let $y>0$ and let $V,V'$ be nonnegative, finite-valued random variables with
$$
V'=V \ \text{ on } A=\{Y^{(n)}<y\},\qquad V'\geq V \ \text{ on } B=\{Y^{(n)}\geq y\}.
$$
Then $\Gamma_{V}\leq\Gamma_{V'}$.
\end{lemma}

\begin{proof}
We notice that the conditions or the lemma imply the following relations, for $j\in\{1,...,m\}$:
\begin{align*}
A^V_j = A^{V'}_j\subset A \\
B^V_j\subset B^{V'}_j\subset B,
\end{align*}so we simply write $A_j$ for either $A^V_j$ or $A^{V'}_j$ and let $E_j=A_j\setminus A_{j+1}$, $j<m$. Notice that $A_m=B^V_m=B^{V'}_m=\emptyset$. 

We write:
\begin{align*}
\Gamma_V= &\ \sum_{j=1}^{m}\Bigl (w\big(A_j\cup B^{V}_{j-1}\big)- w\big(A_j\cup B^{V}_{j}\big)\Bigr)\\
=&\ w\big(A_1\cup B^V_0\big)- w\big(A_1\cup B^{V}_{1}\big) +w\big(A_2\cup B^{V}_{1}\big)- w\big(A_2\cup B^{V}_{2}\big)+...
+w\big(A_m\cup B^{V}_{m-1}\big)- w\big(A_m\cup B^{V}_{m}\big)\\
=&\ w\big(A_1\cup B\big)- w\big(A_m\cup B^{V}_{m}\big)- \sum_{j=1}^{m-1} w\big((A_{j+1}\cup B^{V}_{j})\cup E_j\big) -w\big(A_{j+1}\cup B^{V}_{j}\big)\\
\le & \ w\big(A_1\cup B\big)- w\big(A_m\cup B^{V'}_{m}\big)- \sum_{j=1}^{m-1} w\big((A_{j+1}\cup B^{V'}_{j})\cup E_j\big) -w\big(A_{j+1}\cup B^{V'}_{j}\big)\\
=&\ \Gamma_{V'}.
\end{align*}
The inequality above is due to Lemma \ref{lem:dimreturns}. Also we have used: $w\big(A_m\cup B^{V}_{m}\big)=w\big(A_m\cup B^{V'}_{m}\big)(=0)$.
\end{proof}

\begin{lemma}[Discrete case]\label{lem:discFSD}
There exists $\Qr^{(n)}_Z\in \nabla\Pc(Z^{(n)})$,
  such that for every $y\ge0$ and every $\Qr\in \nabla \Pc(X^{(n)} )$
\begin{equation}\label{eq:discreteapprox}
   \Qr[Y^{(n)}\ge y]\;\le\;\Qr^{(n)}_Z[Y^{(n)}\ge y].
\end{equation}
\end{lemma}

\begin{proof}
For $y=0$ both sides of \eqref{eq:discreteapprox} are equal to one, so we fix $y>0$ and use the notation $\Gamma_V$ and the identity \eqref{eq:GammaMax} introduced before Lemma \ref{lem:promotion}. We take
$$
\Qr^{(n)}_Z:=\Qr_{Y|Z^{(n)}}\in\nabla\Pc(Z^{(n)}),
$$
which does not depend on $y$. By \eqref{eq:GammaMax}, applied to $X^{(n)}$ and to $Z^{(n)}$, it suffices to show:
$$
\Gamma_{X^{(n)}}\leq \Gamma_{Z^{(n)}},
$$
since then, for every $\Qr\in\nabla\Pc(X^{(n)})$, $\Qr[Y^{(n)}\ge y]\le\Gamma_{X^{(n)}}\le\Gamma_{Z^{(n)}}=\Qr^{(n)}_Z[Y^{(n)}\ge y]$.

We introduce the auxiliary random variable:
$$
\widehat Z^{(n)}:=yX^{(n)}{\bf 1}_{\{Y^{(n)}<y\}}+Z^{(n)}{\bf 1}_{\{Y^{(n)}\geq y\}}.
$$
 Notice that $ Z^{(n)}\leq  \widehat Z^{(n)}$, with equality on the set $B:=\{Y^{(n)}\geq y\}$ (on $A:=  \{Y^{(n)}<y\}$ one has $Z^{(n)}=X^{(n)}Y^{(n)}<yX^{(n)}$).
Consequently, indexing both sums by the union of the two value sets, for every index $j$,  the sets $B^Z_{j-1}\setminus B^Z_j$ and $B^{\widehat Z}_{j-1}\setminus B^{\widehat Z}_j$ coincide (the two variables agree on $B$), while  $A^Z_j\cup B^Z_j=\{Z^{(n)}>t_j\}\subset\{\widehat Z^{(n)}>t_j\}=A^{\widehat Z}_j\cup B^{\widehat Z}_j$. Consequently, writing $E_j=B^Z_{j-1}\setminus B^Z_j$, Lemma \ref{lem:dimreturns}  applies term by term:
$$
w\big ((A^Z_j\cup B^Z_j)\cup E_j\big)-w\big (A^Z_j\cup B^Z_j\big ) \geq w\big ((A^{\widehat Z}_j\cup B^{\widehat Z}_j)\cup E_j\big )-w\big (A^{\widehat Z}_j\cup B^{\widehat Z}_j\big )
$$
and we find after summing over $j$
$$
\Gamma_{Z^{(n)}}\geq \Gamma_{\widehat Z^{(n)}}.
$$

Now consider the random variable $\widehat Z^{(n)}/y$; it equals $X^{(n)}$ on $A=\{Y^{(n)}< y\}$, and on $B=\{Y^{(n)}\geq y\}$ it equals $X^{(n)}(\frac{Y^{(n)}}{y})\geq X^{(n)}$. Lemma \ref{lem:promotion}, applied with $V=X^{(n)}$ and $V'=\widehat Z^{(n)}/y$, gives
$$
 \Gamma_{\widehat Z^{(n)}/y} \geq \Gamma_{X^{(n)}}.
$$
Finally, by the scale invariance of $\Gamma$ noted before Lemma \ref{lem:promotion}, we find
$$
\Gamma_{Z^{(n)}}\geq \Gamma_{\widehat Z^{(n)}}=  \Gamma_{\widehat Z^{(n)}/y} \geq \Gamma_{X^{(n)}},
$$that proves the lemma.
\end{proof}

\noindent{\it Step 2. Passing to the limit $n\to\infty$.} The sequence $\Qr^{(n)}_Z, n\ge 1$ lies in the weakly compact scenario set $\Sc$, so we can take a weakly convergent subsequence $\sigma\subset \Nr$. The limit $\Qr_Z$ of $\(\Qr^{(n)}_Z,\)_{n\in\sigma}$ is by Lemma \ref{lem:subgrinter} an element of $\nabla\Pc(Z)$. Take $y>0$ and $\delta>0$. By weak convergence we have $\lim \Qr^{(n)}_Z[Y>y]=\Qr_Z[Y>y]$.  For $n$ big enough we have that $\Vert Y^{(n)}-Y\Vert_\infty \le \delta$ and hence  $\{Y>y\}\supset \{Y^{(n)}>y+\delta\}\supset \{Y>y+2\delta\}$. Consequently for $n$ big enough and by Lemmas \ref{lem:subgrinter} and \ref{lem:discFSD} we have
$$
\Qr^{(n)}_Z[Y>y]\ge \Qr^{(n)}_Z[Y^{(n)}>y+\delta]\ge \max_{\Qr\in\nabla(\Pc)(X)}\Qr[Y^{(n)}>y+\delta]\ge \max_{\Qr\in\nabla\Pc(X)}\Qr[Y>y+2\delta].
$$
If we take the limit for $n\rightarrow \infty$ we then find
$$
\Qr_Z[Y>y]\ge \max_{\Qr\in\nabla\Pc(X)}\Qr[Y>y+2\delta].
$$
We can now let $\delta\downarrow 0$ and find that 
$$
\Qr_Z[Y>y]\ge \max_{\Qr\in\nabla\Pc(X)}\Qr[Y>y].
$$
This completes the proof in the case $X\ge\varepsilon>0$. The general case is again done using a limit procedure. We take $X\ge 0$ and for $\varepsilon>0$ we replace $X$ by $X+\varepsilon$ and $Z$ by $Z^\varepsilon =(X+\varepsilon)Y.$  This will not change the subgradient of $X$! For each $\varepsilon$ we then find $\Qr^\varepsilon_Z\in\nabla \Pc(Z^\varepsilon)$ such that for each $y>0$:
$$
\Qr^\varepsilon_Z[Y>y]\ge \max_{\Qr\in\nabla\Pc(X)}\Qr[Y>y].
$$
By weak compactness of the scenario set $\Sc$ we can take a subsequence and suppose that $\Qr^\varepsilon_Z$ converges weakly to $\Qr_Z$. The convergence of $\Qr^\varepsilon_Z[Y>y]$ to $\Qr_Z[Y>y]$ then concludes the proof of Theorem \ref{thmXY}.
\end{proof}

 \section{Actuarial pricing using Arrow--Debreu coalitions}\label{sec:equilibria}
The aim of this section is to identify the set of equilibrium allocations presented in Theorem \ref{prop:Main1}. Our approach is to introduce and study a  generalisation of the previous model. Additional inequality constraints are introduced, as compared to the set of inequalities in \eqref{eq:fairallocation}, shrinking the feasible set, so that it can be characterised. See also  \cite{CocDel20a} for a similar approach, where the problem to solve is however different. 

So far, we have assumed that a potential buyer of insurance can take action to either accept a defaultable contract that promises to insure 100\% of the risk, or not accept the contract.  Now, we also allow for partial coverage decisions. Assume agent $i$, exposed to risk $X_i$,  prefers to only partly cover the loss $X_i$, e.g. at some level $0\leq \xi_i\leq X_i$, while retaining the risk $X_i-\xi_i\geq 0$. How much should be the cost for buying partial insurance? 
  
 Let $$\Ic= \{\xi\mid \xi\text{ random variable }\Fc \text{-measurable}, 0\leq \xi\leq L\}.$$ We interpret $\Ic$ as the set of insurable risks, that we want to price in a fair way. We extend the notion of fair premia from vectors in $\mathbb R^n_+$  to functionals, that for a level of asset value K, map  $\Ic$ to a non-negative constant, to be interpreted as a corresponding premium.  The measurability conditions are admissibility conditions: the contracts are specified ex ante for risks with realisations  that can be measured ex post.  Also, by the principle of insurable interest, total liability in an insurance company cannot exceed total risk exposure (by all agents). In practice,  the levels of coverage may be limited to a few possible contracts that an agent may choose from, and so the set $\Ic$ may be larger than the set of possible insurance liability, for which fair valuation is needed in practice, but  includes all partial sums $\sum_{j \in A}X_j$, and also caps, floors, proportional insurance, etc.

We now introduce the notion of  {\it premium calculation rule} (to generalize the premium allocation vector), and the corresponding notion of fairness, as follows:
\begin{defi}\label{defiFairFuzzy}
\begin{itemize}
\item[(i)] A {\em premium calculation rule} corresponding to a targeted asset value $K$, where  $K$ is a non-negative constant, is an affine mapping $\varphi_K:\Ic\to\Rb_+$ satisfying:
  \begin{equation}
  \varphi_K(L)\leq K.
  \end{equation}

\item[(ii)]A premium calculation rule $\varphi_K$ is said to be {\em fair }if for any  $\xi\in \Ic$, the following holds:
\begin{equation}\label{eq:fairallocation2}
\varphi_K(\xi)+\Pc ( \xi -Y_K(\xi)) \leq \Pc(\xi) 
\end{equation}
where 
$$
Y_K(\xi):=\xi\(1\wedge\frac{K}{L}\).
$$ 
\end{itemize}
\end{defi}
\begin{rem}\label{remf} In the framework of the last section, the defaultable contracts promise  100\% insurance of the risk. The set of possible aggregate liability of the insurance firm is $\{\sum_{i\in S}X_i,\; S\subset N\}\subset \Ic$, i.e., depends on which agents buy insurance. If  $\varphi_K$ is a fair premium  rule, then the vector $(\varphi_K(X_1),...,\varphi_K(X_n))$ is a fair premium allocation, in the sense of Definition \ref{def:fairness}.
\end{rem}

The interpretation of these definitions is similar to the previous ones.  The insured agents contribute by an overall of  $\varphi_K(L)$ into the initial asset value.  Implicitly, it assumes that the equity-holders contribute with the remaining part $K-\varphi_K(L)$, so that the targeted asset value $K$ is met. 
 Then, if the total risk $L$ is insured,   the random variable $Y_K(\xi)$ represents the actual indemnity payment at date 1, the compensation for the risk  $\xi\leq L$, when accounting for the insolvency risk. 
 Any partial risk $\xi$ is cheaper to insure using a fair pricing rule (derived under the assumption that the grand coalition prevails) and default-free re-insurance, rather than by stand-alone default-free insurance at cost $\Pc(\xi)$.

 \subsection{An Arrow--Debreu fuzzy game}
 In Theorem \ref{theo:main}, we identify a set of fair premium calculation rules. To this end, and following \cite{CocDel20a}, we introduce a non-atomic fuzzy game; the problem to solve here is nonetheless different from the one studied in \cite{CocDel20a}. The cooperative game below will be called an ``Arrow--Debreu'' game, because of the shift in perspective: elements $\omega\in \Omega$ become the players, with player $\omega$ having a corresponding risk $L\one_\omega$. To accommodate possible non-atomicity of the game,  coalitions are given by the elements in the sigma-algebra $\mathcal F$. We first introduce this Arrow--Debreu game and study its fuzzy version, before identifying a set of fair premium calculation rules in  Theorem \ref{theo:main}. For the link with the original $n$-player game from the previous section, see the discussion in Remark \ref{rem:con}.
 
The Arrow--Debreu game is the cost game $(\Omega,\Fc,\gamma)$, where the characteristic function $\gamma:(\Omega,\Fc)\to \mathbb R_+$ is given by
 $$
 \gamma(A):= \Pc(L\one_A)-\Pc\((L-K)^+\one_A\),\quad A\in \Fc.
 $$ 
 A fuzzy coalition is an element of 
 $$\Lambda:=\{\lambda\mid \Fc\text{-measurable; } 0\leq \lambda\leq 1,\; \gamma\text{-almost everywhere}\}.$$
  We use the following extension of the characteristic function, which measures costs of fuzzy-coalitions: $\Gamma:\Lambda\to \mathbb R_+$:
  \begin{equation}\label{eq:Lambda}
  \Gamma(\lambda):=  \Pc(L\lambda)-\Pc\((L-K)^+\lambda\),\quad \lambda\in \Lambda.
  \end{equation}
  We refer to the quadruple $(\Omega,\mathcal F, \Lambda, \Gamma)$ as the fuzzy Arrow--Debreu game. The fuzzy core, also called the Aubin core (Aubin \cite{Au})  of this game is given by the set of the cost allocations that withstands incentives of any fuzzy-coalitions to split from the grand coalition $\Omega$. Formally, it is given by:
  $$
\widetilde\Cc(\Gamma):=\left\{\mu\; \text{additive measure on }(\Omega,\Fc) \;\middle|\; 
\begin{array}{l}
\displaystyle \mu(\Omega)=\Gamma(1), \\[6pt]
\displaystyle \int\lambda d \mu\leq \Gamma(\lambda),\;  \forall \lambda\in\Lambda
\end{array}
\right \}.
$$ 
Given that
$$
\forall A\in\Fc,\quad \gamma(A)=\Gamma(\one_A),
$$
we have that the fuzzy core is contained in the core of $\gamma$
$$
\widetilde\Cc(\Gamma)\subset \Cc(\gamma):=\left\{\mu\; \text{additive measure on }(\Omega,\Fc) \;\middle|\; 
\begin{array}{l}
\displaystyle \mu(\Omega)=\gamma(\Omega), \\[6pt]
\displaystyle \mu(A)\leq \gamma(A),\;  \forall A\in\Fc
\end{array}
\right \}.
$$  
Moreover, the continuity property of $\Pc$ implies the same continuity property for $\gamma$. In particular, under the assumption of  continuity from above,  the core and the fuzzy-core --- when non empty--- contain sigma-additive measures (for more details and additional references, see the discussion in Section \ref{sec:Proofs}). 
\begin{rem}\label{rem:con} The fuzzy Arrow--Debreu game becomes equivalent to the $n$-player game $(N,2^N,c)$ from the previous section (see \eqref{eq:costfunction}), if we replace $\Lambda$, the set of allowed fuzzy-coalitions, with the smaller set 
$$
\left \{\lambda_A:= \(\sum_{i\in A}X_i\)/L,\; A\in 2^N\right \}\subset \Lambda,
$$ since
$$
c(A)=\Gamma\(\lambda_A\),\quad A\in 2^N.
$$In its current form, the inequalities appearing in the definition of the fuzzy-core $\widetilde\Cc(\Gamma)$ contain all the needed  equalities for fairness.
In particular, if $\mu\in \widetilde\Cc(\Gamma)$, then setting
$$
\pi_i:=\int \lambda_{\{i\}}d\mu= \int \frac{X_i}{L}d\mu,\quad i\in N,
$$ we obtain a fair premium allocation  $\boldsymbol \pi=(\pi_1,...,\pi_n)^\top$. This construction links the fuzzy-core of the Arrow--Debreu game with fair premium allocations. 
\end{rem}

  \subsection{Fuzzy core and fair premia}
  
  Our next task, assuming continuity from above for $\Pc$, is to prove that  $\widetilde\Cc(\Gamma)\neq \emptyset$ and identify some of its elements.
  
This problem is also non-standard: the functional $\Gamma$ is not commonotonic, nor convex  on $\Lambda$. However, the set function $\Fc\ni A\mapsto \gamma(A)$ is submodular, as is proved below: 
\begin{prop}\label{prop:setfunctionc}
The set function $\gamma(A)=\Gamma(\one_A)$ defined on $\Fc$ is a 2-alternating cost function, that is, it satisfies for all $A,B\in\Fc$:
$$
\gamma(A\cap B)+\gamma(A\cup B)\leq \gamma(A)+\gamma(B).
$$
\end{prop}

\begin{proof}
We observe that for any $A\in \Fc$, the random variables  $(L\wedge K)\one_A$ and $(L-K)^+\one_A$ are commonotonic and sum up to $L\one_A$; therefore:
\begin{align}\label{ineqnuak}
\gamma(A)= \Gamma(\one_A) =\Pc((L\wedge K)\one_A)\quad \forall A\in \Fc.
\end{align}

 We denote $Z=(L\wedge K)$. Using the representation of $\Pc$ in \eqref{Palter} and the submodularity of $w$, cf. \eqref{eq:submodularity}, we have that for any $A,B\in \Fc$,
\begin{align*}
\gamma(A\cup B)&+\gamma(A\cap B)=\Pc\(Z\one_{A\cup B}\)+\Pc\(Z\one_{A\cap B}\)\\
&=\int_0^\infty w\((Z\one_A\vee Z\one_B)>a\)da+\int_0^\infty w\((Z\one_A\wedge Z\one_B)>a\)da\\
&=\int_0^\infty w\(\{Z\one_A>a\}\cup \{Z\one_B>a\}\)da+\int_0^\infty w\(\{Z\one_A>a\}\cap \{Z\one_B>a\}\)da\\
&\leq \int_0^\infty w\(Z\one_A>a\)da+\int_0^\infty w\(Z\one_B>a\)da\\
&\leq \Pc\(Z\one_A\)+\Pc\(Z\one_B\)=\gamma(A)+\gamma(B).
\end{align*}
\end{proof}
Another important remark is that the functional $\lambda\mapsto\widetilde \Gamma(\lambda):=  \Pc(\lambda (L\wedge K))$ is convex, and coincides with $\gamma$ when restricted to sets. However, in general we only have an inequality:
$$
\Gamma(\lambda)\leq \widetilde\Gamma(\lambda)
$$
with equality for $\lambda$ indicator of sets. These facts lead to the following upper bound for $\widetilde \Cc(\Gamma)$:
\begin{theo}\label{thm:upperbound}The following inclusion holds:
$$
\widetilde \Cc(\Gamma)\subset \widetilde \Cc(\widetilde \Gamma).
$$
\end{theo}
\begin{proof}
Let $\mu\in\widetilde \Cc(\Gamma)$. Then $\mu(\Omega)=\Gamma(1)=\Pc(L\wedge K)=\widetilde\Gamma(1)$ (cf. \eqref{ineqnuak} with $A=\Omega$) and, for every $\lambda\in\Lambda$, $\int\lambda \,d\mu\leq \Gamma(\lambda)\leq\widetilde\Gamma(\lambda)$. Hence $\mu\in\widetilde \Cc(\widetilde\Gamma)$.
\end{proof}
The next result writes this upper bound in more explicit terms and, importantly, provides a lower bound for $\widetilde \Cc(\Gamma)$.

 \begin{theo}[Bounds of the fuzzy core of the game $\Gamma$]\label{lem1}
\begin{equation}
(L\wedge K)\cdot\nabla \Pc\(L\)\subset \widetilde \Cc(\Gamma)\subset(L\wedge K)\cdot\nabla \Pc\(L\wedge K\).
\end{equation} 
\end{theo}

\begin{proof} 
We first show $(L\wedge K)\cdot\nabla \Pc\(L\)\subset \widetilde\Cc(\Gamma)$.\\
Let $\lambda$ be a random variable with $0\leq \lambda\leq 1$ and let $\Qr\in \nabla \Pc(L)$. Since $(L-K)^+$ is a nondecreasing function of $L$, Lemma \ref{lem:nablaexpression} implies $\nabla \Pc(L)\subset \nabla \Pc((L-K)^+)$; in particular $\Qr\in \nabla \Pc((L-K)^+)$. We now apply Theorem \ref{thmXY} with $X=(L-K)^+$ and $Y=\lambda\one_{L>K}$, so that $Z=XY=\lambda(L-K)^+$: there exists $\Qr^\lambda\in \nabla \Pc(\lambda(L-K)^+)$ such that:
\begin{itemize}
\item[i.] $\Er_{\Qr^\lambda}[\lambda\one_{L> K}]\ge\Er_{\Qr}[\lambda\one_{L> K}]$;
\item[ii.] by Lemma  \ref{lem:pasting}, 
$$
\Pr^\lambda:= \Qr |_{\{L \leq K\}}+\Qr^\lambda |_{\{L>K\}}  \in \Cc_\sigma(w).
$$
\end{itemize}

Let $\alpha =(L\wedge K)\cdot\Qr$, that is $\alpha \in (L\wedge K)\cdot\nabla \Pc\(L\)$. Then, using the above, we find

\begin{align}\nonumber
\int \lambda d \alpha+\Pc(\lambda(L-K)^+) & =\Er_{\Qr}[\lambda(L\wedge K)]+\Er_{\Qr^\lambda}[\lambda(L-K)^+]\\\nonumber
&=\left(\Er_{\Qr}[\lambda L\one_{L\leq K}]+\Er_{\Qr^\lambda }[\lambda L\one_{L> K}]\right)+ K\left(\Er_{\Qr}[\lambda\one_{L> K}]- \Er_{\Qr^\lambda}[\lambda\one_{L> K}]\right).
\end{align}

By definition of $\Pr^\lambda$,  
$$
\Er_{\Qr}[\lambda L\one_{L\leq K}]+\Er_{\Qr^\lambda }[\lambda L\one_{L> K}]=  \Er_{\Pr^\lambda }[\lambda L]. 
$$
Using i.\ and ii.\ above, we get
\begin{align}\nonumber
\int \lambda d \alpha+\Pc(\lambda(L-K)^+) & 
\le \Er_{\Pr^\lambda }[\lambda L] \leq  \sup_{\tilde \Pr\in \Cc(w)} \Er_{\tilde \Pr}[\lambda L]=  \Pc(\lambda L).
\end{align}
Consequently:
$$
\int \lambda d \alpha\leq \Gamma(\lambda).
$$

We now show the inclusion: $\widetilde \Cc(\Gamma) \subset(L\wedge K)\cdot\nabla \Pc\(L\wedge K\)$. This follows from Theorem \ref{thm:upperbound} and the following:
$$
\widetilde \Cc(\widetilde \Gamma)= (L\wedge K)\cdot\nabla \Pc\(L\wedge K\).
$$ This equality is proved as follows. By definition $\nabla \Pc(L\wedge K)=\Sc\cap\{\mu\mid \int L\wedge Kd\mu = \Pc(L\wedge K)\}$. Take now $\nu\in (L\wedge K)\cdot \nabla\Pc(L\wedge K)$; then obviously $\nu(\xi)\le \widetilde \Gamma(\xi)$ for all $\xi\in L^\infty$, and $\nu(\Omega)=\Pc(L\wedge K)=\widetilde\Gamma(1)$. This shows that $(L\wedge K)\cdot\nabla \Pc(L\wedge K)\subset \widetilde \Cc(\widetilde \Gamma)$. Conversely, take $\nu\in \widetilde \Cc(\widetilde \Gamma)$ then  $\nu$ satisfies $\nu(\lambda)\leq \Pc(\lambda Z)$ for all $\lambda: (\Omega,\Fc)\to[0,1]$. This implies that $\nu$ satisfies $\nu(\xi)\leq \Pc(\xi (L\wedge K))$ for all $\xi\in L^\infty$. Hence $\nu\in (L\wedge K)\cdot\Sc$. But then $\nu(\Omega)=\Pc(L\wedge K)$ shows that $\nu\in (L\wedge K)\cdot\nabla\Pc(L\wedge K)$.

\end{proof}

The following theorem obviously implies Theorem \ref{prop:Main1}: 
\begin{theo}[Fair premium calculation rules]\label{theo:main}
 Assume that $\Pc$ is continuous from above. Let $\Qr\in \nabla \Pc(L)$ and consider the following premium rule:
\begin{equation}\label{fairrule}
\varphi_K(\xi):=\Er_{\Qr}\[\xi\(1\wedge \frac{K}{L}\)\],\quad \forall \xi\in\Ic.
 \end{equation}Then, $\varphi_K$ is a fair premium calculation rule.
\end{theo} 

\begin{proof}
Using the notation \eqref{eq:Lambda}, Definition \ref{defiFairFuzzy} may be reformulated in the following two equivalent forms:
\begin{itemize}
\item[(a)] a premium calculation rule is fair if for any $\lambda\in[0,1]$, satisfying  $\lambda L\in \Ic$, the following holds:
\begin{equation}\label{eq:fairallocation3}
\varphi_K(\lambda L) \leq\Gamma(\lambda), 
\end{equation}
\end{itemize}
or, alternatively,
\begin{itemize}
\item[(b)] a premium calculation rule is fair if for any $\xi\in \Ic$:
\begin{equation}\label{eq:fairallocation4}
\varphi_K(\xi) \leq\Gamma(\xi/L).
\end{equation}
\end{itemize}

We notice that the premium calculation rule defined in  \eqref{fairrule} satisfies:
$$
\varphi_K(L)=\Er_{\Qr}[L\wedge K]=  \Pc(L\wedge K)=\Gamma(1)
$$since $\Qr\in \nabla \Pc(L)\Rightarrow \Qr\in \nabla \Pc(L\wedge K)$ by Lemma \ref{lem:nablaexpression}.
Therefore, if the fuzzy-core $\widetilde \Cc(\Gamma)$ is not empty,  its elements can be used for building fair premium rules $\varphi_K$  via  
$$
\varphi_K (\xi):=\int( \xi/L)d\mu,\quad \text{ for }\mu \in \widetilde \Cc(\Gamma),\;  \xi\in\Ic. 
$$
Finally, Theorem \ref{lem1} and the continuity property ensure existence of the probability $\Qr$, so that $\mu= (L\wedge K)\cdot \Qr\in  \widetilde \Cc(\Gamma)$. 
\end{proof}

\section{Discussion:  regulation, re-insurance, surplus participation}\label{conclusion}
We conclude this paper by a reflection on a certain number of extensions and interpretations of our framework. A realistic insurance setting includes a regulator, who imposes risk-based solvency rules, in the form of a minimum asset cushion, or an option for the insurer to use re-insurance for mitigating insolvency risk. We also discuss the role of the organisational form of the insurer (stock company versus mutual).

\subsection{Solvency regulation and minimal equity capital} We assume a regulator imposes a lower bound on  the asset value $K$ of an insurance firm with liability $L$. This takes the form:
\begin{equation}\label{eq:regconstraint}
K\geq \Kc(L)
\end{equation}for $\Kc:L^\infty\to \mathbb R$ being a convex minimum capital functional, admitting the representation:
$$
\Kc(\xi)=\sup_{\Qr\in \Sc_{\rm reg}}\Er_\Qr[\xi]
$$
with $\Sc_{\rm reg}$ being the regulator's scenario set.

Assume now that the targeted asset value  is the minimal regulatory one, i.e., $K= \Kc(L)$, and that shareholders contribute to the asset value at the level the equilibrium equity capital $-\Pc(-(L-K)^-)$, as derived in Theorem \ref{prop:Main1}. Then, the map: 
$$
L\mapsto -\Pc(-(L-\Kc(L))^-)=\inf_{\Qr\in \Sc}\Er_\Qr\[\(\sup_{\Qr'\in \Sc_{\rm reg}}\Er_{\Qr'}[L]-L\)^+\]
$$ from $L^\infty$ to $\mathbb R_+$ gives the minimal level of equity in an insurance company, as a function of the company's liability. It can easily be checked that it is non-negative, positively homogeneous and translation invariant, but it fails to be monotone, and lacks convexity in general (except when $\Pc$ is linear, that is, under our continuity assumption, when the set function  $w$ is a probability, in which case convexity --- though not monotonicity --- is restored). Lack of convexity in the presence of default risk is not surprising, as discussed  in \cite{CocDel20a}  (see also \cite{CocRoc18}, where non-convexity is associated with shareholders gambling behaviour in the presence of default risk and limited liabilities).

The failure of convexity has an economic consequence worth stressing. Denote the above map by $\Ec$. Since $\Ec$ is positively homogeneous, convexity is equivalent to subadditivity; whenever convexity fails, there exist liabilities $L_1,L_2$ with
$$
\Ec(L_1+L_2)> \Ec(L_1)+\Ec(L_2).
$$
In such a situation, shareholders can strictly reduce the total equity they need to commit by writing the two liability portfolios in two separate legal entities, each satisfying the regulatory constraint \eqref{eq:regconstraint}. Equilibrium pricing under limited liability thus attaches a value to the legal-entity structure itself, and solvency regulation of the form \eqref{eq:regconstraint} does not by itself remove the incentive to split (nor, when the reverse inequality holds, the incentive to merge). This stands in contrast with the coherent-risk-measure paradigm, that rewards the pooling of risks.

\subsection{Re-insurance} Most insurance companies in practice enter some reinsurance deals, to mitigate their insolvency risk; our framework can be used to allocate --- per insurance contract --- the cost of re-insurance. Assume the insurance company uses re-insurance that pays  in case of default. This means that for an asset level of $K$,  $(L-K)^+$ represents the re-insurance coverage at time 1. Using our analysis, the insurance company can use the following pricing method: first, fix  some $\Qr\in\nabla \Pc(L)$ to be the pricing measure. Then:
\begin{itemize}
\item[-] agent $i\in\{1,...,n\}$ is charged premium at the level of a default-free contract, i.e. $\pi_i=\Er_\Qr[X_i]$;  
\item[-] the premium $\pi_i$ is split in 2 parts, as follows:  $k_i:=\Er_\Qr[Y^{(\Xb,K)}_i]$ contributes to the formation of the asset value, and $r_i:=\Er_\Qr[X_i-Y^{(\Xb,K)}_i]$ is agent's  contribution to the reinsurance cost. 
\item[-] Equity capital is given as $k_0:=-\Pc(-(L-K)^-)$ (as derived in Theorem \ref{prop:Main1}).
\end{itemize}
One can check that the asset value is indeed $K$: $\sum_{i=0}^nk_i=K$. The value of the reinsurance contract in this case is $\sum_{i=1}^nr_i= \sum_{i=1}^n \Er_\Qr[X_i-Y^{(\Xb,K)}_i]= \Er_\Qr[L-L\wedge K]= \Pc((L-K)^+)$ (using that $\nabla \Pc(L)\subset \nabla \Pc(L\wedge K)$).  It may be argued that in practice, the  reinsurance contract can be cheaper, as the re-insurer diversifies its liability portfolio in a larger pool than a single insurer. A possible cost difference represents a gain that could also be allocated to all agents; this problem  would necessitate additional modelling assumptions, and is not studied here.

\subsection{Mutual insurance and surplus participation}
The equilibrium of Theorem \ref{prop:Main1} presupposes a stock company: an outside shareholder contributes the equity capital $k_0=-\Pc(-(L-K)^-)$ and, in exchange, retains the surplus $(K-L)^+$ at time 1; the insured agents pay fair premia and no ex post surplus participation is required. It is instructive to compare this with the opposite organisational form, the mutual. There, the policyholders themselves supply the equity and share the surplus: say agent $i$ contributes a fraction $\theta_i$ of $k_0$, with $\sum_{i=1}^n\theta_i=1$, and receives $\theta_i(K-L)^+$ at time 1. The time-1 position of agent $i$ then consists of a defaultable payoff plus a surplus participation, which is precisely the situation analysed in \cite{CocDel20a}, where fairness was shown to force an explicit surplus-sharing rule. The two papers can thus be read as treating different organisational forms of insurance: with outside equity capital, cooperative pricing can be organised so that the insurer retains its surplus (the present paper), while when the surplus stays inside the pool --- as in a mutual, or in with-profit linked contracts --- fairness requires policyholders' participation in the surplus (\cite{CocDel20a}). Intermediate arrangements, in which only part of the equity is external, could be analysed by combining the two frameworks.

\end{document}